# Modern Science and Technologies Enable Shallow Disposal of High-Level Radioactive Waste

Haruko M. Wainwright*[1,2], Tianjia Huang[2], John McCloy[3], Mavrik Zavarin[4], Miles Denham[5] and Craig H. Benson[6]

1. Department of Nuclear Science and Engineering, Massachusetts Institute of Technology

2. Department of Civil and Environmental Engineering, Massachusetts Institute of Technology

3. School of Mechanical and Materials Engineering, Washington State University

4. Department of Chemistry, California State University, East Bay

5. Panoramic Consulting Inc.

6. Department of Civil and Environmental Engineering, University of Wisconsin, Madison

*Corresponding author: Haruko M. Wainwright

**Email:** hmwainw@mit.edu

## Abstract

The concept of deep geological repositories (DGRs) for high-level radioactive waste (HLW) emerged before modern environmental science and regulations were established. Hazardous-waste disposal in general has since moved from "release, bury and forget" to engineered containment with institutional control. Here, we evaluate shallow disposal of vitrified HLW using transparent generic performance-assessment models of groundwater exposure pathways. We consider two concepts: (1) an engineered disposal cell in an arid, unsaturated setting and (2) a repository in a saturated, reducing clay formation. Under specific but realistic design and hydrogeological conditions, peak dose rates remain below existing regulatory benchmarks. Sorption confines most radionuclides within the engineered barrier for 1 million years. Mobile radionuclides – internal carcinogens analogous to chemical ones – reach the aquifer after 10,000 years, but the durability of the waste form limits their concentrations and dose consequences. We also discuss current regulatory gaps and the potential benefits of shallow disposal. In addition, the results highlight the safety functions shared by shallow and deep repositories – containment, retardation and dilution – and underscore the sufficiency of DGRs and the need for their design optimization. More broadly, this study motivates risk-informed, consistent waste-disposal strategies across the nuclear fuel cycle and across industries.

# 1. Introduction

Geological disposal of high-level radioactive waste (HLW) was first formally proposed by the US National Academy of Sciences (NAS) in 1957 (NRC, 1957). The NAS report identified three options: emplacement in salt mines, “fluid” injection into the deep subsurface, and conversion to insoluble solids for storage in dry mines or in surface facilities. The latter two broadly parallel current US practice for chemical hazardous waste: each year in the US, about 1 million tons of solid waste are disposed of in 23 shallow land-disposal cells, while about 22 million tons of liquid waste are injected into the deep subsurface (ASCE, 2025).

These “options” had morphed into a “combination” – a solid, insoluble waste form emplaced in a deep geological formation (often salt) – by the time the first US HLW disposal regulations were established in the early 1980s (10 CFR 60; 40 CFR 191). This was during the Cold War when fear of radiation was high (Weart, 2012), and when radiation was among the few formally recognized carcinogens, whereas many chemical carcinogens – their toxicity then unknown – were released with limited regulation (Ashford and Caldart, 2008). The technical basis for regulation was still immature, as were disposal science and technologies. In fact, the science advisory board of the US Environmental Protection Agency (USEPA) acknowledged that the 10,000-year compliance period was “in large part arbitrary” (USEPA, 1984). Since then, deep geological repositories (DGRs) have been developed primarily for HLW, based on multibarrier systems that combine natural barriers and engineered barrier systems (EBS) (Birkholzer et al., 2012). Additionally, extensive performance assessments (PAs) evaluate safety over periods of up to 1 million years (Apted and Ahn, 2017; Ewing and Park, 2021).

Meanwhile, chemical hazardous waste regulations and disposal technologies were established in the US in the 1980s and 1990s under the Resource Conservation and Recovery Act (RCRA; 40 CFR 264). Together with the Clean Air and Clean Water Acts, RCRA shifted waste management from “release and dump” to containment, although permitted discharges of toxic pollutants still continue today (USEPA, 2023). RCRA disposal cells are near-surface engineered containment systems with double geomembrane liners over compacted low-permeability clay (Bonaparte et al., 1987; Benson and Daniel, 1994a, b). Their design is prescriptive and requires no site-specific PA. Beyond the 30-year post-closure care period, land-use restrictions remain in place indefinitely unless the regulator approves otherwise (40 CFR 264.117). Similar shallow systems are used for low-level radioactive waste (LLW), although 10 CFR 61, unlike RCRA, requires PAs under various scenarios. Indefinite institutional control and monitoring are also required at uranium mill tailings disposal sites (USNRC, 2003; Bush, 2015), and at many large contaminated sites (e.g., Superfund sites), where non-degrading contaminants remain in place (Ellis and Hadley, 2009; Schmidt et al., 2018; Meray et al., 2022).

These developments over the past forty years have exposed four fundamental issues with DGRs. First, increasingly elaborate designs have not necessarily increased public confidence; expensive canisters and greater depth have instead reinforced the perception that nuclear waste is exceptionally dangerous, complicating siting and storage (Abbott, 2020). Second, the deep subsurface can no longer be assumed inaccessible: modern hydrocarbon and geothermal wells reach several kilometers. The 655-m-deep Waste Isolation Pilot Plant (WIPP) for transuranic (TRU) waste is, for example, surrounded by numerous wells 1.5–4.7 km deep (US DOE, 2014). Third, stringent requirements – applied only to HLW – have resulted in inconsistent environmental protection across the nuclear fuel cycle. Recent DGR safety studies focus on long-lived mobile beta emitters and uranium decay products (Cook et al., 2026; Finsterle et al., 2026), yet reprocessing facilities release these beta emitters to the environment today (Wainwright et al., 2025), while large inventories of uranium decay products sit in depleted uranium and mill tailings managed at the land surface, some in disposal cells within communities (US DOE, 2026). Fourth, the stringent DGR requirements – addressing hypothetical risks in distant futures – burden the current generation and environment. Mining copper, titanium and other barrier metals has environmental impacts, while DGR costs can divert resources from pressing chemical contamination. In addition, unresolved disposal issues have impeded nuclear energy expansion and decarbonization.

Wainwright et al. (2026) recently highlighted the similarity in long-term hazard between HLW and persistent or non-degrading chemical hazardous waste. Long-lived radionuclides have low specific activity, which is inversely proportional to half-life. Because they generally do not emit intense, high-energy gamma radiation, their toxicity arises primarily through ingestion and inhalation, analogous to chemical carcinogens. Observations at former nuclear-weapons sites further suggest that risk is often dominated by a few mobile radionuclides, while most have limited groundwater mobility owing to low solubility and strong sorption (Cook et al., 2026; Wainwright et al., 2026). These mobile radionuclides are generally less carcinogenic than actinides and some persistent chemical carcinogens, such as dioxin and PFOA (Wainwright et al., 2026). Yet such risk-relevant information – radiation types and mobility – is not reflected in the definition of HLW: the US defines HLW by origin (spent fuel or its reprocessing), whereas the International Atomic Energy Agency (IAEA) generally classifies waste by activity concentration and half-life (Figure 1 in IAEA, 2009).

In this study, we explore the feasibility of shallow HLW disposal, analogous to that of RCRA hazardous waste and LLW. We focus on vitrified HLW from reprocessing because fissile inventories in spent nuclear fuel (SNF) raise security concerns, although the relevance to direct disposal is discussed later. We consider two concepts: (1) a “dry” repository, a shallow disposal cell above the water table in an arid environment, and (2) a “wet” repository below the water table in clay-rich bedrock beneath the weathering zone. In addition to shallow disposal technologies, both designs build on decades of scientific advances in two areas: borosilicate glass, a waste form supported by experimental, field and natural-analogue evidence (e.g., McCloy et al., 2024; Gregg et al., 2025; Marcial et al., 2025); and radionuclide sorption onto bentonite and rocks under oxidizing and reducing conditions (Zavarin et al., 2022). The design goal is that, even in the worst case of a well drilled near the repository, the aquifer concentration remains low and people are protected. This goal relies on inherent physicochemical safety functions (“fail-safe”), paralleling the evolution in nuclear reactor design from active to passive and inherent safety features (Fleming et al., 2024).

As a generic study, our assessment uses conservative, simplified models similar to those in European DGR license applications, which are valued for their transparency and verifiability (Norman and Kjellbert, 1990; Nagra, 2010; Smith, 2026). Such models typically represent each geological medium as homogeneous and handle parameter uncertainty through probabilistic sampling. We address post-closure safety beyond several hundred years, after short-lived fission products (e.g., Cs-137, Sr-90) have decayed and decay heat has diminished. We take no credit for canisters, because (1) they are expected to have failed by then; (2) thicker canisters are not necessarily more protective, since their corrosion releases toxic metals; and (3) durable materials such as copper are costly and valuable to present-day society. We further assume a constant waste-form dissolution rate with the initial surface area, and no radioactive decay in the transport calculation, although the ingrowth of radioactive inventory is quantified. These assumptions are conservative and make the contribution of each safety function – containment, retardation and dilution – explicit. As numerical screening benchmarks, we use the US Yucca Mountain dose standards (40 CFR 197). Because shallow and deep disposal rely on the same safety functions, albeit to different degrees, this study also improves our understanding of DGRs.

# 2. Disposal Designs and Systems

## 2.1. “Dry” Shallow Disposal Concept

We consider a representative engineered near-surface disposal cell, of the type typically used for LLW and hazardous waste, in a semi-arid or arid environment (Figure 1a). The design represents currently available shallow-disposal technologies. At the surface, a final cover – hydrologically and ecologically congruent with the surrounding environment – serves as a percolation and biota-intrusion barrier. At the base, a thick bentonite liner limits downward water flux. The design yields percolation rates that are often less than 0.1 mm/yr (Albright et al., 2004) and remain on the order of 1 mm/yr even in the post-degradation period (Fayer and Szecsody, 2004; Mehta et al., 2017; Lee et al., 2018).

We assume that the underlying geological medium consists of sedimentary rock or unconsolidated sediments with no major fractures or other preferential flow paths. At the Hanford Site, for example, observed fractures are infilled with low-permeability materials, which also makes contaminant transport relatively predictable (Mehta et al., 2017). We further assume that the site avoids seismic and volcanic hazards, and that erosion is addressed through cover design (Johnson, 2002), landscape evolution modeling (Barnhart et al., 2020), and site selection (Portenga and Bierman, 2011). Although climate over the next million years is uncertain, previous PAs have handled this uncertainty parametrically by representing glacial cycles as changes in infiltration and percolation rates (e.g., Faybishenko, 2007; Brown et al., 2026).

We consider a repository of vitrified HLW from the Japanese repository concept (Table 1; NUMO, 2021) with an $N \times N$ array of emplacement positions, with $N = 300$ (Figure 1c). Canisters are spaced 5 m apart, consistent with the decay-heat-constrained layout (NUMO, 2021). This configuration contains 90,000 vitrified waste canisters and occupies a footprint of 1.5 km × 1.5 km (2.25 $km^2$). The total inventory is approximately 72,000 MTHM, greater than the statutory 70,000-MTHM limit for the Yucca Mountain repository (Swift et al., 2008).

Our PA assumes a fully screened well, used for drinking water and irrigation, located just outside the repository (1 m downgradient of the outermost canister; Figure 1c), where radionuclides released along the groundwater flow path have accumulated and concentrations are expected to be highest. Radionuclides released from the vitrified waste migrate downward with percolating water through the clay liner and vadose zone (Figure 1a). Upon reaching groundwater, they are transported laterally through the saturated zone by advection and dispersion. We assume uniform aquifer thickness and hydrogeological parameters, although dispersivity accounts for local-scale heterogeneity (Gelhar et al., 1992). Realistic ranges of hydrogeological parameters and sorption coefficients ($K_d$) are taken from past LLW assessments and a sorption database (see Methods).

## 2.2. “Wet” Shallow Disposal Concept

We also consider a “wet” disposal concept in which waste is emplaced below the water table in a low-permeability aquitard or host-rock formation that remains saturated and geochemically reducing (Figure 1b). Such thick clay formations have been identified at multiple locations across the US (TCEQ, 2008; Kuntz et al., 2011). We further assume that the waste is emplaced well below the weathering zone that generally coincides with a fluctuating water table (e.g., Wang et al., 2021). Instead of specifying the depths, we define the distance to the aquifer within the host rock, which isolates the repository from active groundwater circulation (Condon et al., 2020) and maintains the reducing environment.

Because of the low permeability of the buffer and host rock, radionuclide transport through these barriers is assumed to be diffusion dominated. Once radionuclides reach the interface between the host rock and the aquifer, advection in the aquifer becomes the dominant transport process. The wet repository has the same footprint and canister spacing as the dry-disposal concept (Figure 1c). Each canister is surrounded by a bentonite buffer similar to those used in conventional DGR designs. To facilitate direct comparison with the dry-disposal concept, we assume the same hydrogeological parameters for the shallow aquifer in both concepts. The bentonite and clay rock properties (i.e., diffusion coefficients and $K_d$) are taken from the Swiss DGR assessment (see Methods).

# 3. Results

## 3.1. Dry Repository

We first quantify radionuclide release from the waste form and subsequent transport through the 3-m-thick clay liner and 80-m-thick vadose zone to the water table for the reference case (Figure 2a) with a percolation rate of 1.0 mm/yr, volumetric water content of 0.1 and reference $K_d$ values (Table 2). The exports of Tc-99 and I-129 to the groundwater rise first, at around 20,000–50,000 years, followed by Se-79 after 800,000 years. Those of the other radionuclides remain negligible throughout the 1-million-year simulation. For Tc-99 and I-129, the release from the vadose zone to the aquifer eventually reaches a steady state equal to the waste-form release rate ($Q_{V,i}/Q_i = 1$).

The normalized aqueous-concentration profiles in the vadose zone (Figure 2b) show how sorption controls the transport of Tc-99 and I-129 (weakly sorbing), Np-237 (moderately sorbing), and Pu-239 and Am-243 (strongly sorbing). At 10,000 years, all radionuclides except I-129 ($K_d = 0$ mL/g in the clay liner) remain within the clay liner, and I-129 remains within the vadose zone. By 1 million years, the plume fronts of I-129 and Tc-99 have passed the bottom of the domain, so that their concentrations are uniform and at steady state across the vadose zone. Np-237 is beginning to enter the vadose zone. By contrast, Pu-239 and Am-243 sorb strongly and remain at low aqueous concentrations within the liner. Except for the relatively mobile Np-237, the actinides have retardation factors greater than 100,000 in the clay liner, which limits their migration to less than 1 m over 1 million years.

The radionuclide export entering groundwater is then applied as a time-dependent source term in the saturated-zone transport model with a pore velocity of 0.1 m/d, porosity of 0.3, dispersivity of 20 m and aquifer thickness of 30 m. Due to the relatively high groundwater velocity in the aquifer, the normalized concentration of Tc-99 and I-129 at the well (Figure 2c) rises as soon as the flux from the vadose zone arrives. The steady-state concentration in the saturated zone is not related to the retardation factor but depends on the release rate and hydrogeological properties (Equation 10). Note that the absolute concentration of I-129 is about four orders of magnitude lower than that of Tc-99 because of its lower inventory and waste-form release rate. The waste form is a major control on the aquifer concentration at the steady state.

The peak dose rate for each radionuclide is calculated by multiplying the computed normalized maximum concentration ($C_i/Q_i$) by the waste-form release rate $Q_i$ (evaluated at its minimum and maximum), and by the biosphere dose conversion factor (BDCF) (Figure 2d). At 10,000 years, dose rates are negligible for all radionuclides, and their sum is below the 0.15 mSv/yr screening benchmark based on the Yucca Mountain standard (40 CFR Part 197), because no substantial breakthrough to the water table has yet occurred (Figures 2a and 2b). At 1 million years, the total peak dose rate with the maximum release rate is 0.086 mSv/yr, below the 1 mSv/yr screening benchmark that applies from 10,000 years to 1 million years. Tc-99 is the dominant contributor (0.084 mSv/yr) because of its large inventory and its weak sorption.

We performed 1,000 Monte Carlo (MC) realizations to quantify uncertainty (Figure 3a). Each realization samples $K_d$ values (Table 2), the waste-form release rate $Q_i$ (log-uniform between the minimum and maximum rates), the percolation rate (log-uniform, 0.1–4 mm/yr) and the groundwater pore velocity (log-uniform, 0.01–1 m/d). Within 10,000 years, the 95th-percentile peak dose rate is $1.4 \times 10^{-15}$ mSv/yr, below the 0.15 mSv/yr screening benchmark. Within 1 million years, the arithmetic mean and 95th-percentile peak total dose rates are 0.18 mSv/yr and 0.37 mSv/yr, respectively, both below the 1 mSv/yr benchmark. Tc-99 and Np-237 are the dominant contributors, with 95th-percentile peak dose rates of 0.25 and 0.020 mSv/yr, respectively. Np-237 contributes substantially only in the realizations that combine low $K_d$ values with high percolation rates, which allow it to break through to the groundwater within the assessment period. Although its normalized concentration at the well is much lower than that of Tc-99, its BDCF is about three orders of magnitude greater.

To inform site selection and repository design, we next evaluate how percolation rate, groundwater velocity, and clay-liner and vadose-zone thicknesses affect the peak dose rate (Figures 3b and 3c). We first vary the percolation rate and groundwater velocity in wider ranges, holding the layer thicknesses and $K_d$ values at their reference values. The peak dose within 1 million years responds nonlinearly to these two parameters (Figure 3b). The percolation rate controls the isolation provided by the clay liner and vadose zone, whereas a higher groundwater velocity increases dilution in the aquifer. The peak dose rate rises sharply as the percolation rate approaches 5 mm/yr, because Np-237 then reaches the groundwater within 1 million years. Other mobile radionuclides (Se-79, Tc-99 and I-129) also reach the water table but are diluted enough in the aquifer that their resulting dose rates remain low.

We also evaluate the effects of clay-liner and vadose-zone thicknesses at a percolation rate of 1.0 mm/yr and a groundwater pore velocity of 0.1 m/d with the reference $K_d$ values (Figure 3c). The clay-liner thickness ranges from 1.0 to 5.0 m, and the vadose-zone thickness from 5.0 to 100 m. At 1 million years, a clay liner thicker than 3 m keeps the peak dose rate below the screening benchmark regardless of vadose-zone thickness. Conversely, a sufficiently thick vadose zone allows a thinner liner, provided the surface cover effectively limits percolation. These results show that engineered and natural barriers complement each other: a thicker vadose zone can compensate for a thinner clay liner, whereas sites with a thin vadose zone require a more substantial engineered barrier.

## 3.2. Wet Repository

For the wet repository (Figure 1b), only Se-79 and I-129 migrate through the host rock into the aquifer, with release beginning at approximately 10,000 years (Figure 4a). The contrast with the dry repository (Figure 2) reflects the effect of redox conditions on sorption. Under reducing conditions, the retardation factors of Tc-99 and Np-237 in the host rock increase by more than two orders of magnitude, whereas Se-79 does not sorb and I-129 sorbs only weakly (Table 3). Even with little or no sorption, Se-79 and I-129 cross the 10-m-thick host rock slowly, because anion exclusion lowers their effective diffusion coefficients. The normalized concentration profiles (Figure 4b) show that the other radionuclides remain at low aqueous concentrations, confined within the 0.7-m-thick bentonite for 1 million years, because of their strong retardation. By 1 million years, the Se-79 and I-129 concentration profiles across the host rock are nearly linear, indicating that diffusive transport has approached steady state.

In the aquifer, the Se-79 and I-129 concentrations begin to rise at approximately 10,000 years, when release from the host rock begins (Figure 4c). At 1 million years, the resulting peak dose rate (with the maximum release rate) is 0.054 mSv/yr (Figure 4d), which is below the 1 mSv/yr screening benchmark and is dominated by Se-79. The strong immobilization of Tc-99 and Np-237 is particularly beneficial, given the high inventory of Tc-99 and the large BDCF of Np-237. We also note that the zero $K_d$ values for Se-79 are likely conservative, because several studies have reported significant sorption even under reducing conditions (Iida et al., 2014; Sugiura et al., 2020).

A set of 1,000 MC simulations is then performed to quantify the uncertainty by sampling $K_d$ values (Table 3), the release rate $Q_i$ (log-uniform between the minimum and maximum rates) and groundwater velocity (log-uniform, 0.01–1 m/d). At 1 million years, the arithmetic mean and 95th-percentile peak dose rates are 0.027 mSv/yr and 0.16 mSv/yr, respectively, both of which remain below the 1 mSv/yr screening benchmark (Figure 5a). Se-79 again dominates, with a minor contribution from I-129. This result is consistent with the reference case because the other radionuclides remain strongly retarded and do not penetrate the host rock within 1 million years.

In addition, we vary the bentonite thickness (0.2 – 2.1 m) and host-rock thicknesses (2.0 – 78 m) while holding $K_d$ at the reference values (Figure 5b). All combinations keep the peak dose rate below 0.1 mSv/yr at 1 million years, which is due to the fact that sorbing radionuclides are effectively contained within the bentonite, leaving non/weakly-sorbing Se-79 and I-129 as the dominant dose contributors. With our diffusion parameters, an analytical diffusion-length estimate places the 50% concentration front of a non-sorbing radionuclide at approximately 22 m after 1 million years. Host rock thicker than this does not reach steady state within that time, which reduces the dose further. We note that this exercise is purely for demonstration; in practice, the host rock must be thick enough to isolate the repository from the overlying groundwater circulation.

# 4. Discussion

Our analysis shows that, under specific but realistic hydrogeological, geochemical and waste-form conditions, shallow disposal designs can satisfy the dose benchmark. Predicted dose rates are likely to decrease with more sophisticated models, particularly of waste-form dissolution. At the same time, a site-specific PA is necessary for evaluating each site, involving detailed hydrogeological and geochemical characterizations. Our PA builds on the post-closure strategy of DGRs: a multibarrier system in which three safety functions – containment, retardation and dilution – act together (Apted and Ahn, 2017). Over the 1-million-year simulation period, the EBS contains about 94% and 99% of the radioactivity (measured at 1,000 years; Table 1) in the dry and wet repositories, respectively. The natural barrier – the vadose zone in the dry repository and the host rock in the wet one – provides additional containment and retards moderately sorbing radionuclides. Mobile radionuclides – internal carcinogens analogous to chemical carcinogens – do reach the aquifer after 10,000 years, but their dose consequences stay below the benchmark as long as the repository footprint is large enough, the hydrologic setting is favorable, and the waste form limits the release rate. Our analysis shows that isolation and controlled dilution can complement each other in post-closure safety, although they are often framed as a trade-off (Wainwright et al., 2025).

Because the governing processes are essentially the same as in DGRs despite differences in depth and transport distance, these simplified models also improve our understanding of DGR behavior. Our unsaturated ("dry") design represents Yucca Mountain (although fractured media is not considered), while our saturated ("wet") design represents clay-hosted DGRs. In both, the principal safety functions are limiting radionuclide release by the waste form and limiting advective transport by low percolation in the dry design and low host-rock permeability in the wet one. The dominant dose contributors differ (Tc-99 and Np-237 in the dry repository; Se-79 and I-129 in the wet), reflecting redox-controlled radionuclide mobility. Our results also suggest that proposed clay-hosted DGRs have a large safety margin: in our saturated case, 10 m of clay keeps the peak dose rate below the benchmark, whereas the Swiss and French designs have about 50 m and 70 m.

The wet repository has a relative safety advantage over the dry one: reducing conditions lower the mobility of Np-237 and Tc-99 by more than two orders of magnitude. Np-237 is two orders of magnitude more radiotoxic than Se-79, while Tc-99 accounts for 5.8% of the long-term inventory at 1,000 years, versus <0.1% for Se-79 and I-129. In addition, the uncertainty range is smaller since the dose is dictated by fewer mobile radionuclides. In fact, the oxidizing conditions at Yucca Mountain, which mobilize these radionuclides, were among the criticisms of that site (Long and Ewing, 2004). Saturated-zone groundwater conditions are also less sensitive to climate change (Libera et al., 2019; Xu et al., 2021). Moreover, a wet shallow repository could widen the range of geographically suitable sites.

Travel time of non-sorbing radionuclides to the aquifer or biosphere is one measure of barrier performance, as used in the screening method of Finsterle et al. (2026). In addition to our estimates (~10,000 years), we compiled estimates from previous PAs (Table 4). At shallow disposal sites, calculated travel times to the water table are 1,000–1,600 years at the Hanford LLW disposal site (McMahon and Mayhew, 2021) and exceed 10,000 years at the Andrews and Nevada LLW sites (US DOE, 2006; WCS, 2007; TCEQ, 2008). By contrast, although the Swedish DGR lies about 500 m deep, calculated advective travel times through fractures to the surface are 6–601 years (Lindgren and Marsic, 2025). At Yucca Mountain, modeling indicates travel times to the water table as short as about 3 years along fast flow paths in volcanic tuff (Ye et al., 2007; Knowles et al., 2010), while bomb-pulse Cl-36 data indicate a few decades (Campbell et al., 2003). In fact, chromium contamination at Los Alamos National Laboratory (LANL) crossed about 300 m of fractured volcanic tuff within a few decades (LANL, 2008). DGRs with short travel times often require more elaborate EBS, such as titanium drip shields and copper canisters, raising costs and the environmental burden of extracting these critical materials. Although these comparisons are not a safety ranking, and matrix diffusion also delays solute transport through fractures, they show that greater depth does not by itself guarantee longer travel times.

Our analysis also highlights the importance of the waste form, consistent with recent studies (Brooks et al., 2022; Hines et al., 2026). Mobile long-lived fission products eventually traverse the vadose zone or host rock even in deep borehole disposal (Finsterle et al., 2026). Their flux to the aquifer is then controlled primarily by the waste-form release rate. This is consistent with past sensitivity analyses (Brooks et al., 2022), although our analytical solution makes it more explicit. Even under our conservative assumptions, the waste form takes on the order of 1 million years to dissolve completely. Natural glass analogues independently support the long-term durability of glass waste forms (Chapman et al., 1984; Ewing and Jercinovic, 1986; Lutze et al., 1987; Alexander et al., 2015; Reijonen et al., 2023). In fact, the waste form alone may provide sufficient containment, even in the shallow subsurface. The Swiss DGR assessment defines the BDCF as the annual dose rate per unit annual radionuclide release to the biosphere (Walke et al., 2024; Brown et al., 2026). Applying the reference BDCFs to the Swiss DGR inventory and excluding strongly sorbing, effectively immobile elements, we find that direct release from the vitrified waste form yields a dose rate below the Swiss regulatory limit of 0.1 mSv/yr (Table S1).

This study focuses on vitrified HLW, primarily because of security concerns associated with the higher fissile content in SNF. In addition, heterogeneity in the waste form – including cladding and voids – complicates simple scaling of matrix dissolution times from accelerated laboratory measurements. Nonetheless, several studies have shown that dissolution of the $UO_2$ matrix is solubility-limited even under oxidizing conditions, estimating matrix dissolution times of more than 380,000 years (e.g., Ahn, 2007). Under reducing conditions, the dissolution rate is even lower (Li, 2026), corresponding to dissolution times of $10^6$–$10^8$ years. Moreover, the normalized concentration ($C_i/Q_i$) in our results (Figures 2c and 4c) depends only on the transport conditions, decoupled from the waste form condition. No substantial flux reaches the aquifer within 10,000 years, and most radionuclides do not reach it within 1 million years. Shallow disposal of SNF may therefore be feasible, but demonstrating this is beyond the scope of this study. We still consider reprocessing advantageous because it removes the fissile inventory and creates a standardized waste form. A similar argument may apply to deep-burn TRISO spent fuel, whose robust waste form limits leaching and whose low fissile concentration reduces security concerns (Forsberg and Kadak, 2024).

Assumptions about institutional control and inadvertent human intrusion should also be revisited, given that RCRA and other disposal sites are already under indefinite institutional control. The WIPP experience suggests that even DGRs will need such control, and considerable effort has gone into designing markers to warn future generations of DGR locations (e.g., Trauth et al., 1993; Tondel and Lindahl, 2019). If long-term institutional control is maintained and intrusion is prevented, the remaining exposure pathways are leakage and groundwater transport, which are addressed in this study. In case control is lost, shallow LLW disposal systems incorporate intrusion controls, including intruder barriers, such as reinforced concrete, and recognizable waste forms. Vitrified HLW would likely be recognized as anomalous: archaeologists identify ~1.7-million-year-old tools made of obsidian, a natural volcanic glass, as artifacts by their modified forms (Gallotti and Mussi, 2015). The analyses supporting the LLW regulation further assumed that drilling or excavation would stop within six hours of encountering recognizable waste and that intrusion doses would arise from external exposure (Fetter et al., 1988). For vitrified HLW, the French DGR feasibility assessment estimated an external dose of 0.2–7.4 mSv to an inadvertent intruder handling a waste-bearing drill core, below the 20 mSv annual occupational limit (Andra, 2014). Regardless of institutional control, our analysis shows that we can design a system in which the maximum aquifer concentration is kept below the dose benchmark.

Beyond its potential to lower disposal costs, shallow disposal may offer several alternative safety functions and mechanisms. The shallow subsurface is easier to characterize, which reduces PA uncertainty; easier to monitor, as advances in sensor and geophysical technologies enable early detection of anomalies (Johnson et al., 2010; Schmidt et al., 2018); and easier to remediate if a failure occurs. Historically, the US Nuclear Regulatory Commission (USNRC) has relied on predictive modeling that attempts to account for all credible failure modes. However, the 2014 radiological release at WIPP highlighted the importance of unanticipated failure modes, or “unknown unknowns.” By contrast, the USEPA’s RCRA program requires facilities to be prepared to take corrective action if releases occur. Shallow disposal can therefore be considered more resilient than deep disposal, because it leaves future generations able to maintain containment and correct leaks or other adverse effects. In addition, shallow disposal could allow decay heat to be recovered as a resource during the first 100 years: Sarsenbayev et al. (2024) proposed low-temperature geothermal or heat-pump applications, noting that most geothermal energy originates from the decay of natural radionuclides in the subsurface.

We present this study as a starting point for further studies and discussions. HLW disposal should be reassessed in light of twenty-first-century scientific knowledge, technologies and operational experience. In particular, inconsistencies and arbitrariness in regulations – waste classification, institutional-control assumptions and compliance periods – should be examined across waste streams within the fuel cycle and across industries. Life-cycle analyses of DGRs are also needed to weigh hypothetical risks over a 1-million-year horizon against the societal burden borne by current generations, and against the impact on the current environment that should be preserved for future generations. DGRs may remain a viable option, but the cost, effort and material use needed for sufficient safety should be examined further so that designs can be optimized to minimize these burdens and impacts. Ultimately, waste disposal strategies and regulations should be risk- and hazard-based, prioritizing the most consequential risks to protect the environment across generations.

# 5. Methods: Performance Assessment Model

## 5.1. Radionuclide Inventory

The radionuclide inventory used in this study is based on Japan's generic DGR safety assessment (NUMO, 2021; Supplementary Document 2-3, Table 1). Each canister corresponds to approximately 0.8 metric tons of heavy metal (MTHM) equivalent of SNF at a typical burnup of 45 GWd/MTU (NUMO, 2021). We retain eight long-lived radionuclides based on activity and add Se-79 and I-129 because of their mobility and safety relevance (Krall et al., 2022; Cook et al., 2026), a set that constitutes 99.5% of total activity at 1,000 years. The inventories of Pu-239 and Np-237 grow with time through decay from Am-243 (via Np-239) and Am-241, respectively. Reprocessing removes mobile radionuclides (e.g., I-129, C-14, Cl-36) from high-level waste streams; these radionuclides do not emit significant gamma radiation and are internal carcinogens (Cook et al., 2026). We assume that these radionuclides are managed appropriately by disposal in suitable LLW forms (Riley et al., 2016; Asmussen et al., 2022; Wainwright et al., 2025).

Time-dependent radionuclide compositions and inventories, including ingrowth from decay chains, are computed using the Python package *radioactivedecay* (Malins and Lemoine, 2022). To simplify our model with conservative assumptions, we assume the maximum inventory attained during the simulation period by adding the ingrowth quantity, similar to Finsterle et al. (2026). We note that the decayed fraction of Am-241 and Am-243 is not subtracted from their inventories, so that their inventories are conservative. Radioactive decay is also neglected in the subsequent environmental transport calculations, which is an accurate approximation for the long-lived members and a conservative one for the shorter-lived ones (e.g., Am-241). We also note that the inventory of I-129 is a conservative estimate, assuming 3% of the I-129 in SNF is retained in the glass (NUMO, 2021; Riley et al., 2016).

## 5.2. Radionuclide Release from Waste Form

We follow the radionuclide release model developed by Kawasaki et al. (2004), although we assume the release can start immediately without crediting metal canisters. We assume a congruent release, in which the fractional release rate of each nuclide is the same as that for the waste matrix:

$$\frac{Q_w(t)}{M_w(t)} = \frac{Q_i(t)}{M_i(t)}$$

(1)

where $Q_w(t)$ and $Q_i(t)$ are the release rates of the waste matrix and each radionuclide, respectively, while $M_w(t)$ and $M_i(t)$ are the inventories at time $t$ of waste matrix and radionuclide.

The matrix release rate is defined as the product of the glass dissolution rate (weight per surface area per time) and the initial surface area. The rate at time zero $Q_w(0)$ is the maximum release rate, since the surface area shrinks over time. We assume this maximum release rate to be constant over time, which is a conservative assumption. We define the leach time $T_L$ as the total time required to leach all the waste matrix; then $T_L = M_w(0)/Q_w(0)$. This leach time is the inverse of the fractional degradation rate typically used in other generic assessment studies (e.g., Finsterle et al., 2020). The radionuclide inventory and release rate over time are then given by:

$$M_i(t) = M_i(0)\left(1 - \frac{t}{T_L}\right)$$

(2)

and

$$Q_i(t) = \frac{M_i(0)}{T_L}$$

(3)

We use this value $Q_i(t)$ as the constant-flux boundary condition for the radionuclide transport during the simulation period. This overestimates cumulative release and modeled in-domain activity when the leach time is shorter than the simulation period. We keep this constant source term as an artificial infinite-source upper-bound value. We do not intend this as a realistic process representation; our goal is to set an upper bound for subsequent transport modeling, and to improve our understanding of the subsequent transport process and the barrier performance. We note that there are more sophisticated models available, which remove conservative assumptions and reduce the leach rate (e.g., Du et al., 2021; Wainwright et al., 2024). As another conservative assumption, we do not consider solubility-limited releases in this study, because the solubility estimate has a large uncertainty.

The dimensions of the waste matrix are 0.4 m in diameter and 1 m in length with a mass of 380 kg (NUMO, 2021). The surface area is 1.51 $m^2$, which is then multiplied by the volumetric water content for the wet surface area. The measured dissolution rate is from the data collected under accelerated conditions for the Yucca Mountain assessment: 0.1–10 mg/($m^2$ d) at 25–70 °C and pH 6–8 (O’Connell et al., 1997). The total leach time is then approximately $6.89×10^5$–$6.89×10^7$ yr for the dry repository (assuming a volumetric water content of 0.1), and $1.92×10^5$–$1.92×10^7$ yr for the wet repository.

## 5.3. Dry Repository: Vadose Zone Transport

Within the vadose zone, the radionuclide transport is described by a one-dimensional advection–diffusion equation with a continuous release at $z = 0$, through a two-layer system with a bentonite clay liner with a thickness of $H_C$ and the vadose zone with a thickness of $H_V$:

$$R_{i,j} \frac{\partial C_i}{\partial t} = D_{p,j} \frac{\partial^2 C_i}{\partial z^2} - v_j \frac{\partial C_i}{\partial z}$$

(4)

where $C_i(z, t)$ is the aqueous concentration at elevation $z$ and time $t$. The subscript $j$ represents the clay liner (C) or the vadose zone (V) in each layer, and $D_{p,j}$ and $v_j$ are the solute pore diffusion coefficient and pore velocity in each layer, which is the percolation rate divided by the volumetric water content ($v_j = -q/\theta_j$). Although the low percolation rate makes vertical transport largely diffusion dominated within the clay layer, both advective and diffusive transport are represented because the Péclet number, depending on the transport distance, can be high for a deep vadose zone.

For diffusion, we consider free-water diffusivity with a saturation-dependent tortuosity commonly modeled by the Millington–Quirk relationship (Millington and Quirk, 1961; White and Oostrom, 2000):

$$D_{p,j} = D_w \frac{{\theta_j}^{7/3}}{\varepsilon_j^2}$$

(5)

where $D_w$ is a free-water molecular diffusion coefficient, $\theta_j$ is the volumetric water content and $\varepsilon_j$ is the porosity. The retardation factor $R_{i,j}$ is defined using the linear sorption partitioning coefficient $K_{d,i,j}$ and particle density $\rho_j$:

$$R_{i,j} = 1 + \frac{(1 - \varepsilon_j)}{\theta_j} \rho_j K_{d,i,j}$$

(6)

We note that $\theta_j = \varepsilon_j$ when saturated.

We prescribe the initial condition of $C_i(z, 0) = 0$ over the domain, the constant-flux boundary condition $-Q_i/A$ at $z = 0$ (i.e., the constant flux into the system) and free-flow boundary at the water table, $z = -(H_V + H_C)$, where $A$ is the canister area times the water content, assuming negligible horizontal dispersion during the vertical transport as a conservative assumption. We compute radionuclide export $Q_{V,i}$ to groundwater by integrating the flux over area $A$; this export is used as the source term in the saturated-zone model.

Representative and physically plausible hydrogeological parameter values are selected from previous LLW disposal studies and groundwater assessments. We assume the thicknesses of the clay liner and vadose zone to be 3.0 and 80 m, respectively, with the volumetric water content of 0.1 for both layers. A free-water molecular diffusion coefficient of $2.0 \times 10^{-9}$ $m^2/s$ is applied to all radionuclides (White and Oostrom, 2000). A percolation rate of 1.0 mm/yr is adopted as a reference value, matching the value assumed for percolation after institutional control ends and the barriers degrade in the PA of an existing shallow LLW disposal cell (Fayer and Szecsody, 2004; Albright et al., 2004, 2013; Apiwantragoon et al., 2014; Mehta et al., 2017).

Ranges of $K_d$ values were obtained from two sources (Table 2). Because radionuclide-specific $K_d$ ranges for bentonite under shallow, oxidizing conditions are less well characterized than those under DGR conditions, $K_d$ values for the bentonite liner are derived from the L-SCIE database (Zavarin et al., 2022), which compiles experimental sorption data from multiple institutions. To represent the oxidizing environment of a shallow disposal system, the dataset was restricted to radionuclide species stable under oxidizing conditions and measurements conducted at near-neutral pH (6–8). A log-uniform distribution between the minimum and maximum values is assumed for uncertainty quantification. Because no I-129 data are available under these conditions, a $K_d$ value of 0 mL/g is assigned, representing a conservative assumption of no sorption or retardation consistent with previous PAs (Mariner et al., 2015). For native vadose-zone soils, the range and reference values of $K_d$ are obtained from the previous PAs of a shallow LLW disposal facility that evaluated all radionuclides considered in this study (Krupka et al., 2004).

We can derive the steady-state solution given that the mobile elements’ plume front passes through the bottom boundary and the source is constant. The concentration profile in the vadose zone is:

$$
\frac{C_{i,j}}{Q_i/A} = \begin{cases} \dfrac{1}{|v_C|} + \left( \dfrac{1}{|v_V|} - \dfrac{1}{|v_C|} \right) \exp\left\{ \dfrac{v_C (z + H_C)}{D_{p,C}} \right\}, & -H_C \le z \le 0 \\ \dfrac{1}{|v_V|}, & -(H_V + H_C) \le z \le -H_C \end{cases} \tag{7}
$$

In this case, the solute export from the vadose zone to the saturated zone reaches the steady state of $Q_{V,i} = Q_i$.

The transport equation (Equation 4) is solved with a standard explicit finite-difference scheme. The code uses a fixed 0.1 m spacing (0.05 m above 4.5 mm/yr in Figure 3b) and subtracts the upwind numerical diffusion from the diffusion coefficient. The time step is then chosen to satisfy the stability limit of the explicit scheme for combined advection and diffusion (the Courant and diffusion-number conditions), evaluated separately with the retardation factor of each radionuclide. In the Monte Carlo simulations for uncertainty quantification, the bentonite $K_d$ values are sampled from log-uniform distributions between the minimum and maximum values, while the vadose zone $K_d$ values are from uniform distributions. When the minimum and maximum are both zero (I-129 in bentonite), $K_d$ is fixed at zero.

## 5.4. Dry Repository: Saturated Zone Transport in Aquifer

In the saturated zone, we solve a two-dimensional advection–dispersion equation in an infinite planar domain with a uniform aquifer thickness of $H_A$ and a source at each canister location $(x, y) = (0, 0)$:

$$R_{i,S} \frac{\partial C_i}{\partial t} = -\nabla \cdot (-D \nabla C_i + v C_i) + \frac{Q_{V,i}(t)}{\varepsilon H_A} \delta(x)\delta(y) \tag{8}$$

where $v$ is the groundwater pore velocity in the $x$ direction, $D$ is the dispersion coefficient in the aquifer, $\varepsilon$ is the aquifer porosity, $R_{i,S}$ is the retardation factor for each radionuclide in the saturated zone, and $Q_{V,i}(t)$ is the radionuclide input from the vadose zone to the groundwater for each radionuclide. We assume complete vertical mixing in the aquifer.

We have an analytical solution by integrating the Gaussian distribution of the pulse release over time:

$$C_i(x, y, t) = \int_0^t \frac{Q_{V,i}(\tau)}{4\pi D \varepsilon H_A (t - \tau)} \exp\left\{ -\frac{\left(x - v/R_{i,S}(t - \tau)\right)^2 + y^2}{4(D/R_{i,S})(t - \tau)} \right\} d\tau \tag{9}$$

For mobile elements, the steady state can be reached given that the release from the vadose zone reaches the constant value. The steady state for the concentration is:

$$C_i(x, y) = \frac{Q_{V,i}}{2\pi D \varepsilon H_A} \exp\left(\frac{vx}{2D}\right) K_0\left(\frac{vr}{2D}\right) \tag{10}$$

where $K_0$ is the modified Bessel function of the second kind, order zero and $r = \sqrt{x^2 + y^2}$.

To represent the repository configuration, we use the superposition of concentrations from the $N^2$ canisters, which has been used in a DGR assessment (Nagra, 2010).

$$C_i(x,y,t) = \sum_{l_x=1}^{N} \sum_{l_y=1}^{N} \int_0^t \frac{Q_{V,i}(\tau)}{4\pi D \varepsilon H_A (t-\tau)} \exp\left\{ -\frac{\left(x_{l_x} - (v/R_{i,S})(t-\tau)\right)^2 + y_{l_y}^2}{4(D/R_{i,S})(t-\tau)} \right\} d\tau$$

(11)

where $x_{l_x} = x + (l_x - 1)\Delta$ and $y_{l_y} = y + (l_y - 1)\Delta - (N-1)\Delta/2$. The target metric is the peak concentration $C_i(L, 0, t)$ within 1 million years, where $L$ is the distance to the well (1 m), and $\Delta$ is the canister spacing (5 m).

As a reference case, we assume an aquifer thickness ($H_A$) of 30 m, a groundwater pore velocity of 0.1 m/d, and a dispersivity ($D/v$) of 20 m within the range of several assessments and literature (Gelhar et al., 1992; Arnold et al., 2003; Khaleel, 2025). The porosity and sorption coefficients are the same as those of the vadose zone.

In the computation, we calculate the unit-release concentration, $C_i/Q_i$, and multiply it by the corresponding release rate $Q_i$. We use the steady-state solution (Equation 10) because the transient solution for a time-varying release requires numerically evaluating a convolution integral, which can introduce integration errors. This approximation is justified because groundwater velocity in the saturated zone is much higher than pore-water velocity in the vadose zone. As a result, the saturated-zone concentration adjusts to changes in $Q_{V,i}(t)$ much faster than $Q_{V,i}(t)$ itself changes, so that the saturated zone is effectively at quasi-steady state. For a given release rate $Q_{V,i}(t)$, the steady-state solution is also the maximum attainable concentration, which is conservative. The resulting concentration is converted to an annual dose rate using the biosphere dose conversion factor (BDCF) from the Yucca Mountain PA (Bechtel, 2005, Table 6.2-1).

## 5.5. Wet Repository: Transport in Host Rock

The transport within the bentonite buffer and host rock is diffusion dominated. For the transport within the host rock, we solve a one-dimensional diffusion equation in the same manner as the Swiss DGR assessment (Nagra, 2010).

$$R_{i,j} \frac{\partial C_i}{\partial t} = D_{p,i,j} \frac{\partial^2 C_i}{\partial z^2}$$

(12)

where $j$ represents bentonite (B) or host rock (R), $D_{p,i,j}$ is the pore diffusion coefficient for the $i$-th radionuclide in the $j$-th layer (the effective diffusion coefficient divided by the porosity $\varepsilon_{i,j}$, $D_{p,i,j} = D_{e,i,j}/\varepsilon_{i,j}$), and $R_{i,j}$ is the retardation factor associated with sorption. Neglecting transport in the other spatial dimensions is conservative because it restricts radionuclide spreading to a single direction. The boundary conditions consist of a prescribed radionuclide flux from the waste at $z = 0$ and a zero-concentration condition at the aquitard–aquifer interface. For diffusion-dominated transport, the zero-concentration boundary condition is conservative because it maintains the maximum concentration gradient across the host rock, thereby maximizing the outward diffusive flux. The resulting radionuclide flux from the host rock into the aquifer is then used as the source term for saturated-zone groundwater transport. Transport within the aquifer is described by the advection–dispersion equation, as presented in Section 5.4.

We assume that the bentonite is 0.7 m thick and the host rock is 10 m thick. The ranges of $K_d$ values in the bentonite and clay rock (Table 3) are from the Swiss repository assessment, assumed for reducing conditions (Nagra, 2002). Note that the $K_d$ values of Tc and Np are higher than those for the oxidizing conditions listed in Table 2, consistent with the greater affinity of reduced forms of these radionuclides for mineral surfaces. In addition, following Nagra (2002), we assume anion exclusion effects for Se-79 and I-129: their effective diffusion coefficients are $D_{e,i,B} = 9.47 \times 10^{-5}\ \mathrm{m^2/yr}$ and $D_{e,i,R} = 3.16 \times 10^{-5}\ \mathrm{m^2/yr}$, and the porosities are $\varepsilon_{i,B} = 0.05$ and $\varepsilon_{i,R} = 0.06$ for the bentonite and the host rock, respectively. The effective diffusion coefficients for other radionuclides are $D_{e,i,B} = 6.31 \times 10^{-3}\ \mathrm{m^2/yr}$ and $D_{e,i,R} = 3.16 \times 10^{-4}\ \mathrm{m^2/yr}$, and the porosities are $\varepsilon_{i,B} = 0.36$ and $\varepsilon_{i,R} = 0.12$ for bentonite and clay host rock, respectively.

The diffusion equation (Equation 12) is solved with the same explicit finite-difference scheme as the vadose zone transport. A uniform spacing of 0.1 m is used, since the grid spacing is not constrained by a Péclet number. The time step is chosen to satisfy the diffusion-number stability limit of the explicit scheme, evaluated with the retardation factor of each radionuclide. In the Monte Carlo simulations for uncertainty quantification, the $K_d$ values of the bentonite and the host rock are sampled from log-uniform distributions between their minimum and maximum values (Table 3). Where the minimum and maximum are both zero (Se-79), $K_d$ is fixed at zero. In the aquifer, the hydrogeological parameters and $K_d$ values are the same as for the dry repository described in Section 5.4. The dose rates are computed from the concentration in the same manner as the dry repository case.

## Data Availability:

No new experimental or field data were generated in this study. All input parameters are provided in Tables 1–3 and the Methods, and were taken from published sources: the radionuclide inventory from NUMO (2021); sorption coefficients from the L-SCIE database (Zavarin et al., 2022), Krupka et al. (2004) and Nagra (2002); glass dissolution rates from O’Connell et al. (1997); and biosphere dose conversion factors from Bechtel (2005) and Walke et al. (2024). The model input files and parameters are available at github.com/hmwainw/Disposal_PA_Modeling.

## Code Availability:

The Python code used to perform the performance-assessment calculations and to generate all figures in this study is openly available at github.com/hmwainw/Disposal_PA_Modeling. It includes the waste-form release model, the vadose-zone and host-rock transport solvers, the saturated-zone analytical solution, and the Monte Carlo sampling scripts with the random seeds used. The code requires Python and the open-source packages NumPy, SciPy, Matplotlib and radioactivedecay (Malins and Lemoine, 2022).

## Acknowledgement:

This study is partially supported by the US Department of Energy, Office of Nuclear Energy through the Nuclear Energy University Program (NEUP) under contract DE-NE0009495. This study is also partially supported by the US Department of Energy, under Cooperative Agreement Number DE-EM0005321 entitled ‘Consortium for Risk Evaluation with Stakeholder Participation (CRESP)’ awarded to Vanderbilt University, David S. Kosson, principal investigator. The opinions, findings, conclusions, or recommendations expressed herein are those of the authors and do not necessarily represent the views of the Department of Energy, Vanderbilt University, or the US Nuclear Regulatory Commission. We thank Dr. Robert Budnitz and Prof. Richard Lester for constructive comments, and Dr. Daniel Hawkes for technical editing.

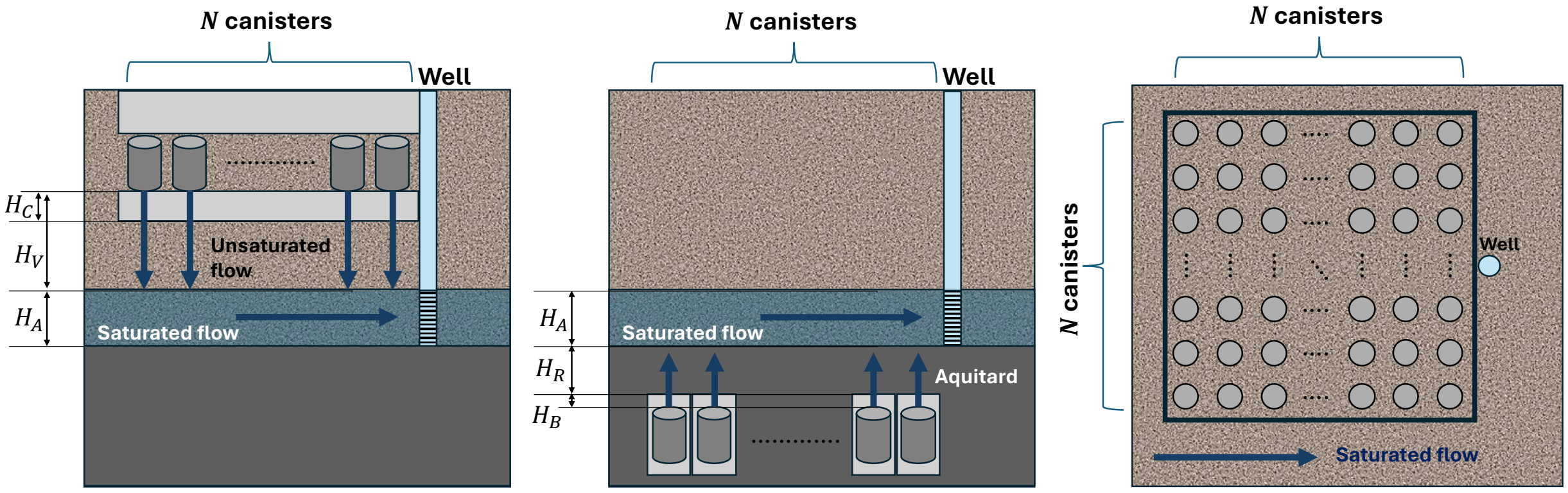

(a) (b) (c)

Figure 1. Shallow disposal designs: (a) above the water table and (b) below the water table in a reducing condition, and (c) the plan view of the repository.

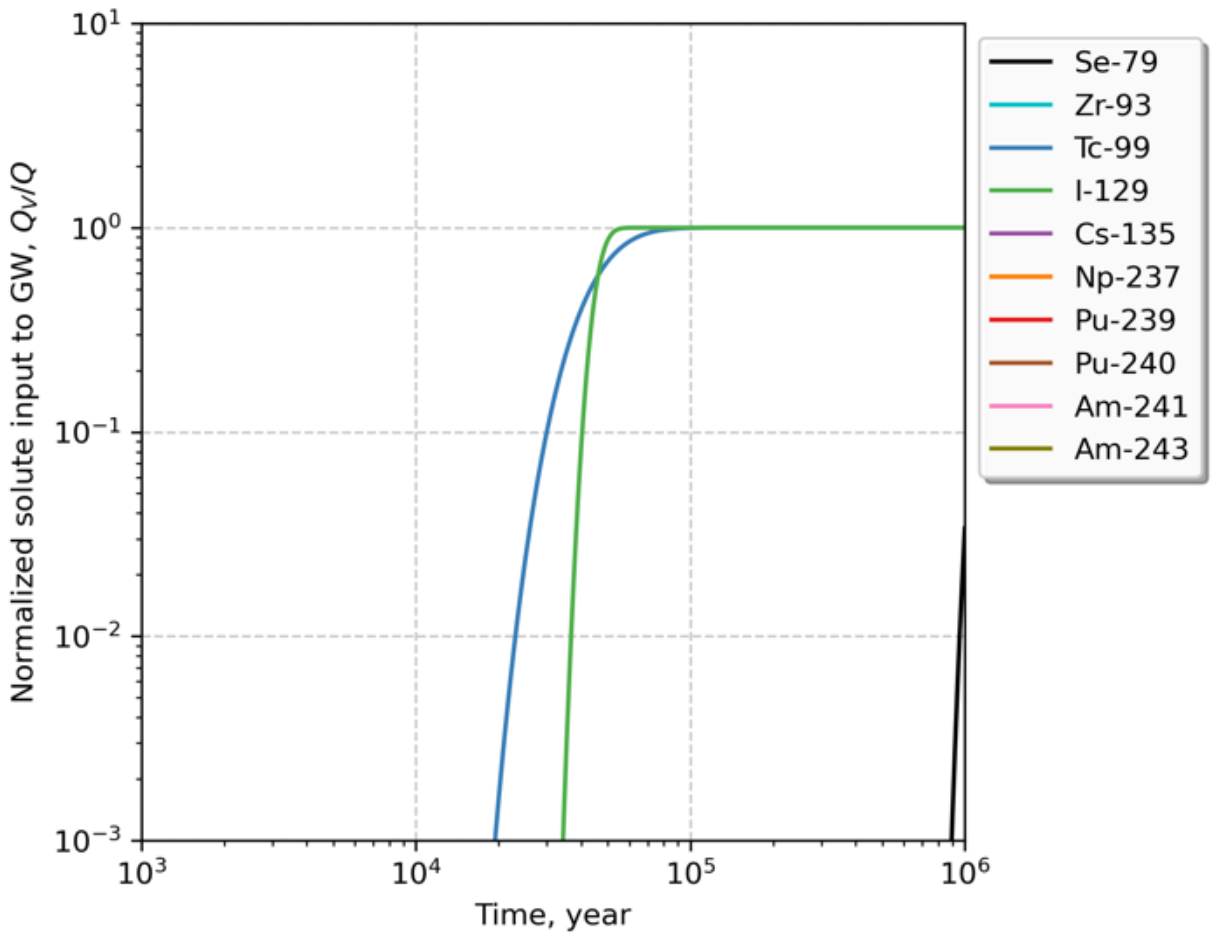

(a)

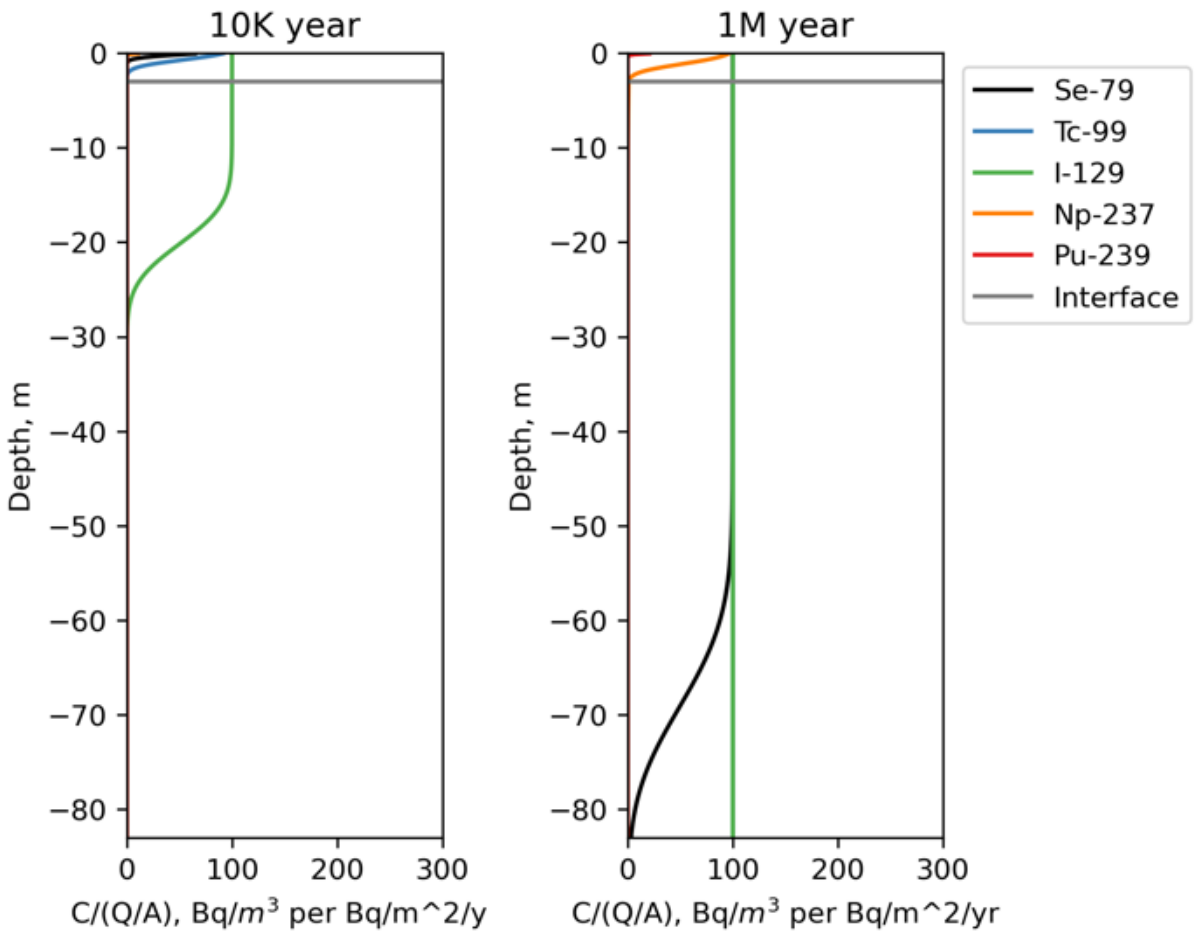

(b)

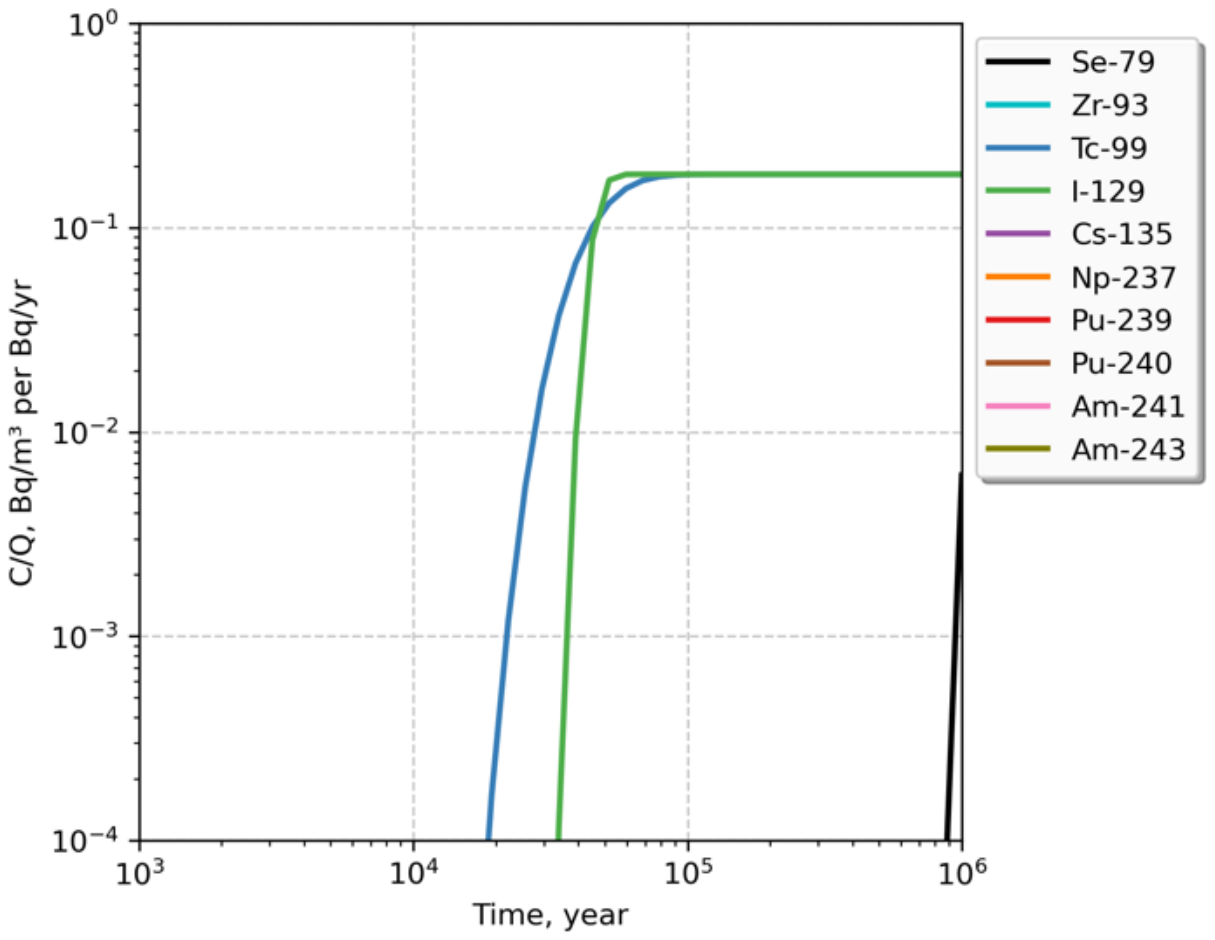

(c)

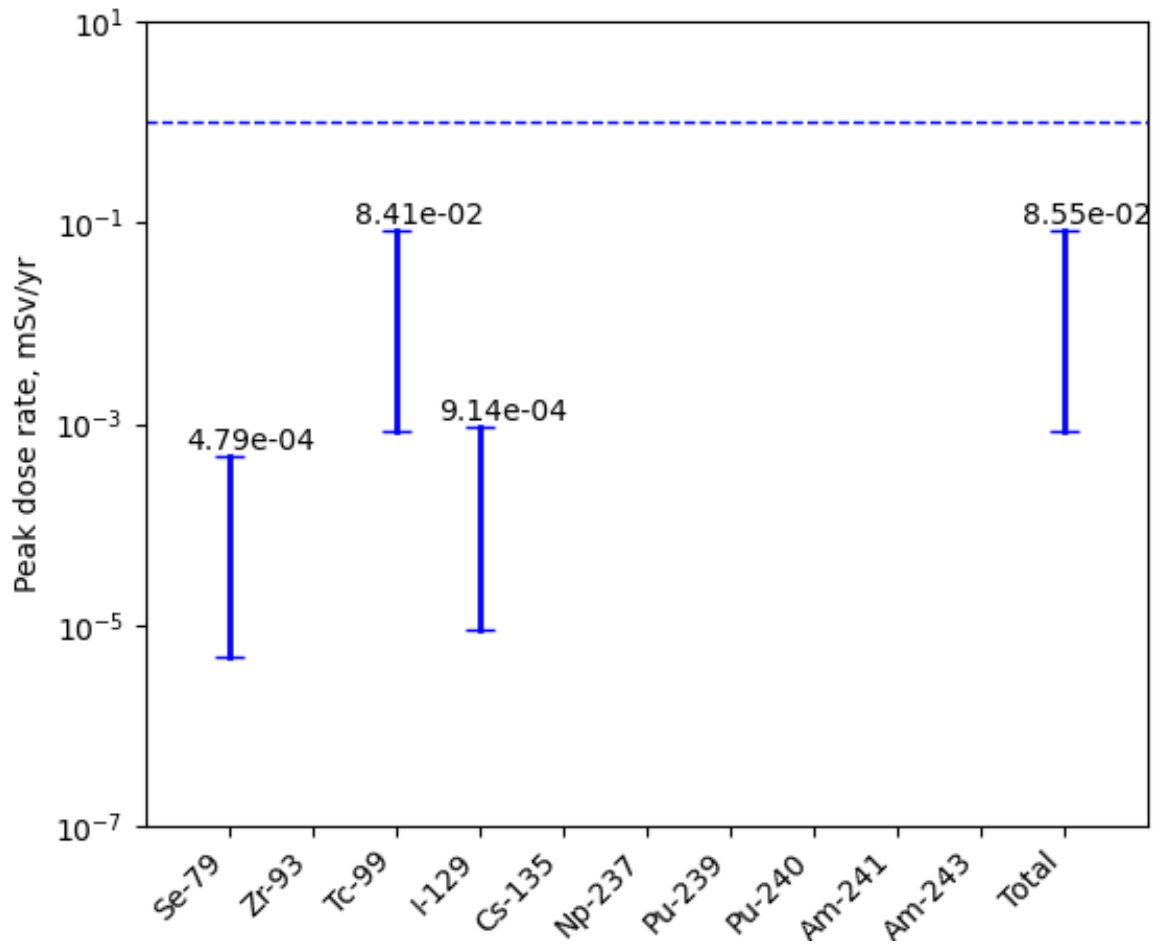

(d)

Figure 2. Dry-repository results for the reference-case parameters: (a) radionuclide fluxes from the vadose zone to groundwater (GW), normalized by the waste-form release rate, (b) normalized concentration–depth profiles of selected radionuclides at 10,000 years and 1 million years, (c) normalized concentration at the well over time and (d) peak dose rates at 1 million years. In (d), the bars show the range from the minimum to the maximum waste-form release rate. The horizontal line marks the 1 mSv/yr screening benchmark.

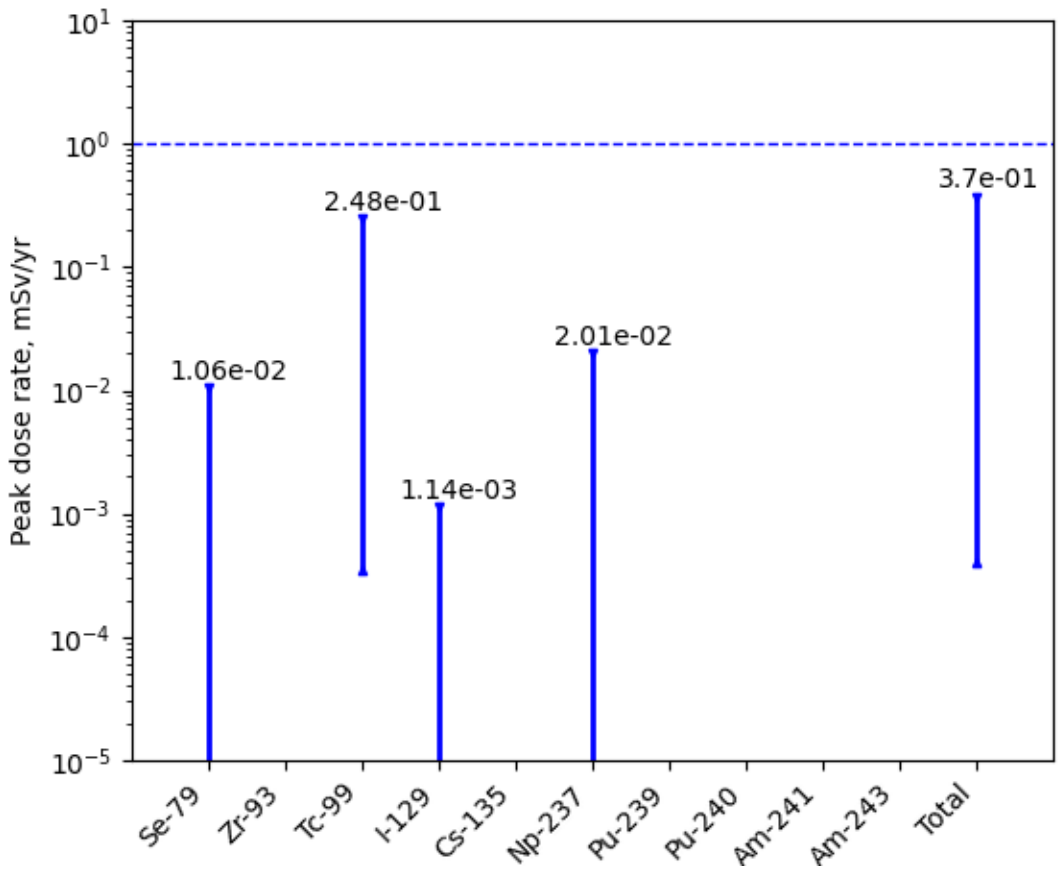

(a)

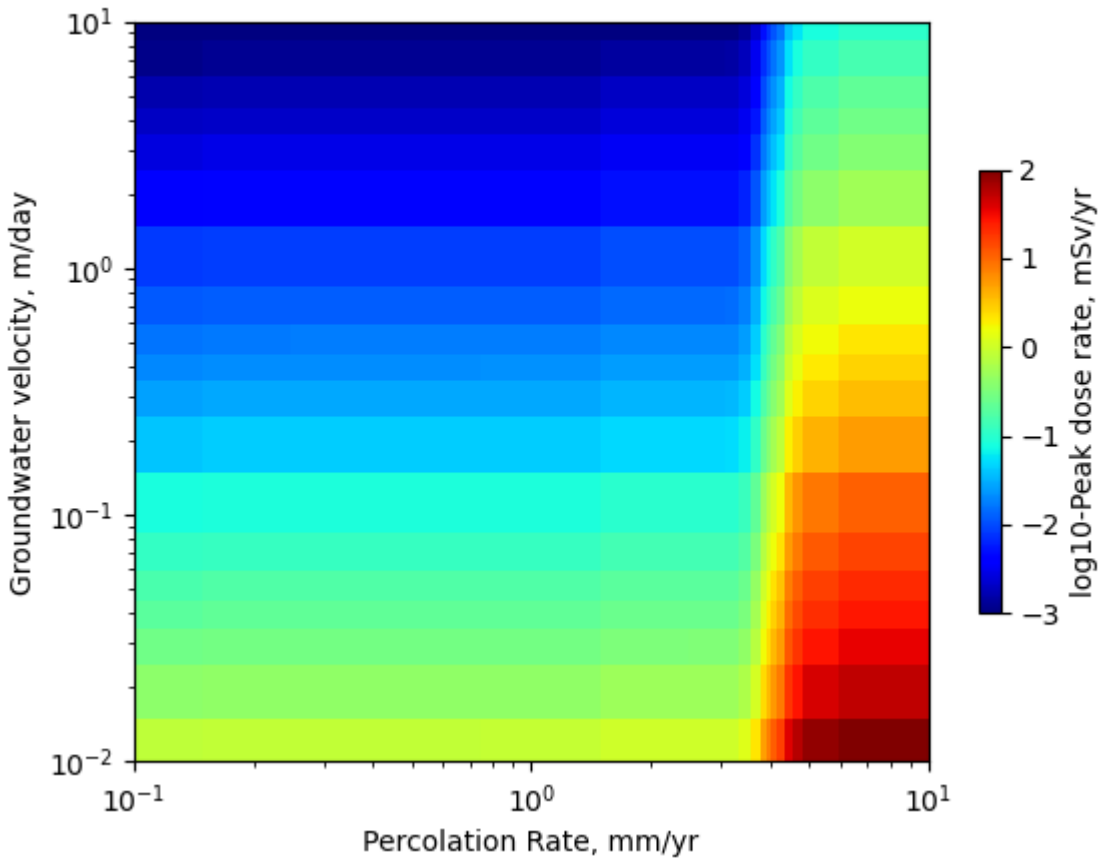

(b)

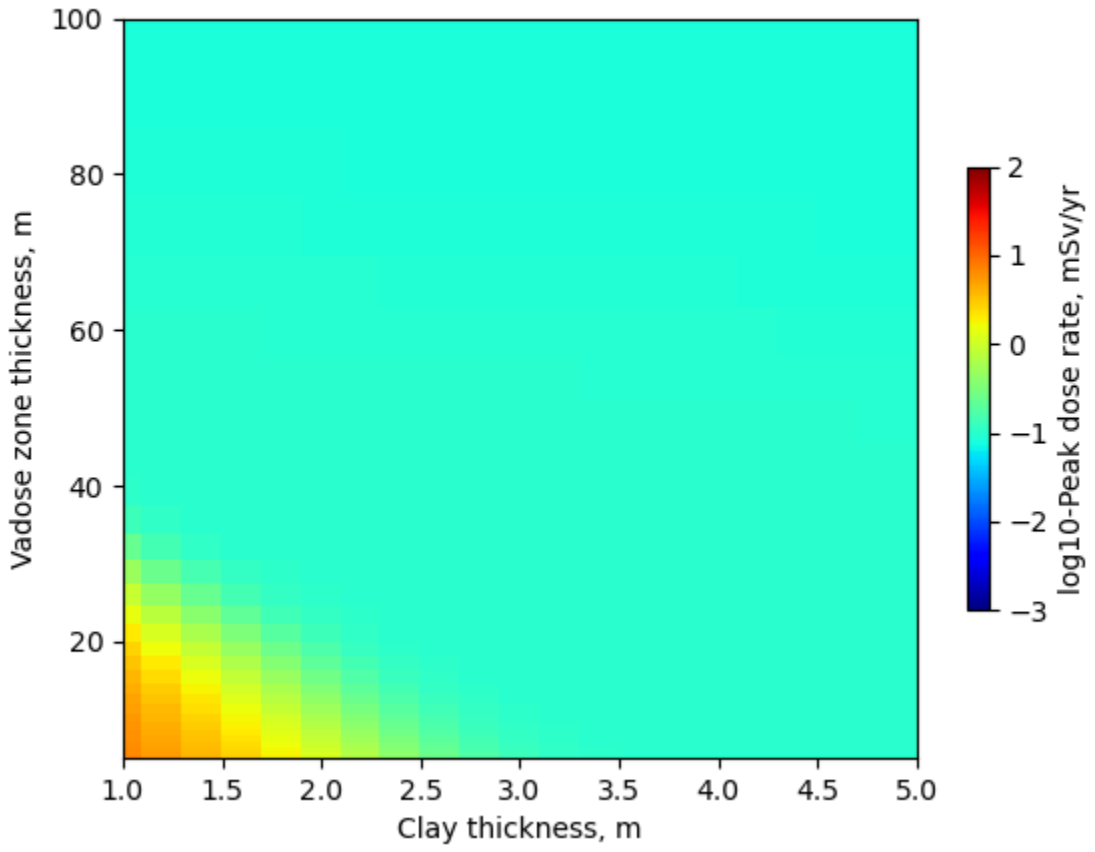

(c)

Figure 3. Dry-repository results under parameter variation: (a) the 5th–95th percentile range of peak dose rates from 1,000 Monte Carlo realizations, which sample the waste-form leach rate, $K_d$ values, percolation rate and groundwater pore velocity, (b) peak dose rate ($\log_{10}$ mSv/yr) as a function of the percolation rate through the vadose zone and the groundwater pore velocity in the saturated zone, and (c) peak dose rate ($\log_{10}$ mSv/yr) as a function of clay-liner thickness and vadose-zone thickness, at a percolation rate of 1.0 mm/yr and a groundwater pore velocity of 0.1 m/d. In (a), the horizontal line marks the 1 mSv/yr screening benchmark. In (b) and (c), $K_d$ values are fixed at their reference values (Table 2) and the waste-form release rate is the maximum rate.

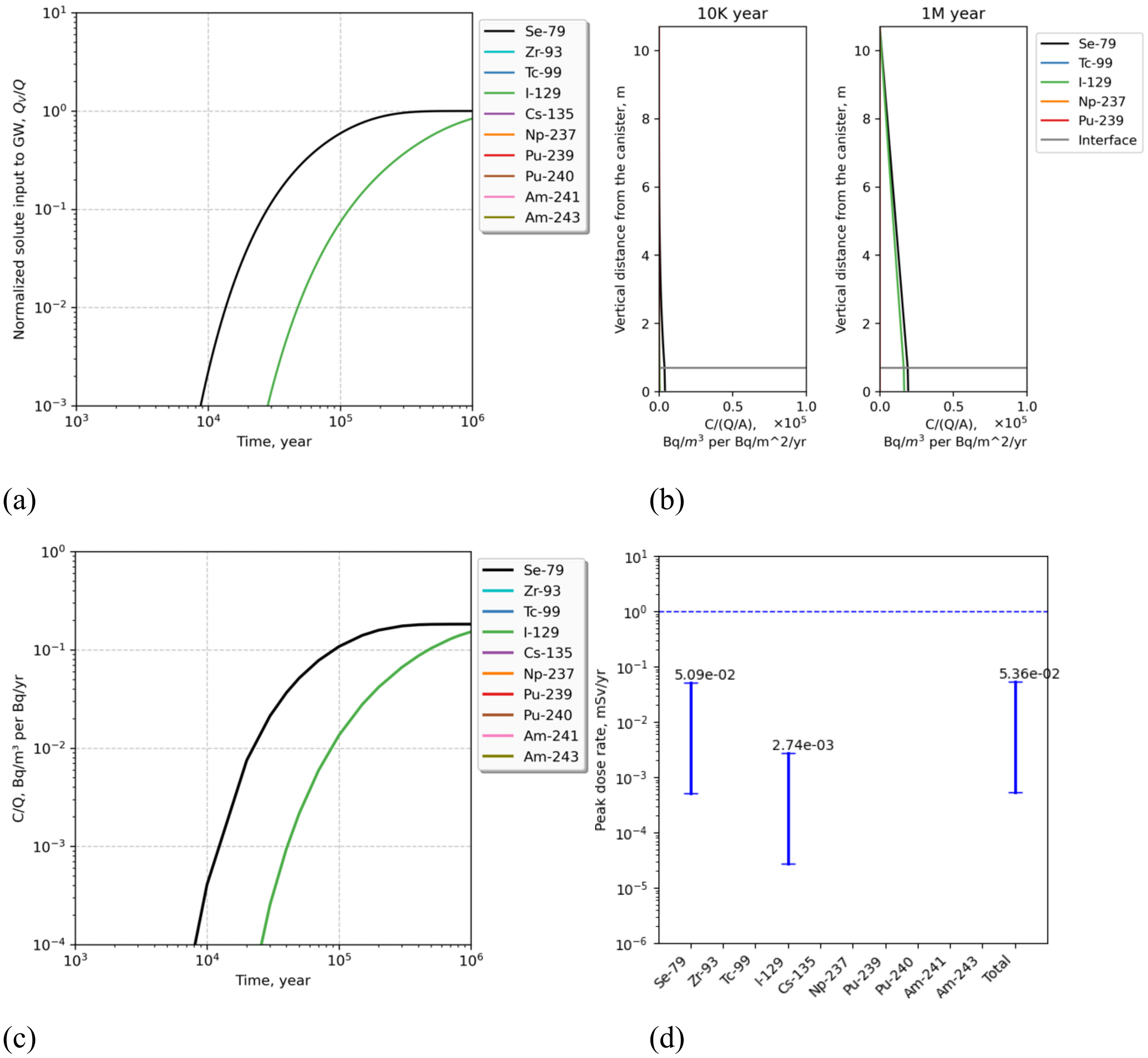

Figure 4. Wet-repository results for the reference-case parameters: (a) radionuclide fluxes from the host rock to groundwater, normalized by the waste-form release rate, (b) normalized concentration–depth profiles of selected radionuclides at 10,000 years and 1 million years, (c) normalized concentration at the well over time, and (d) peak dose rates at 1 million years. In (d), the bars show the range from the minimum to the maximum waste-form release rate. The horizontal line marks the 1 mSv/yr screening benchmark.

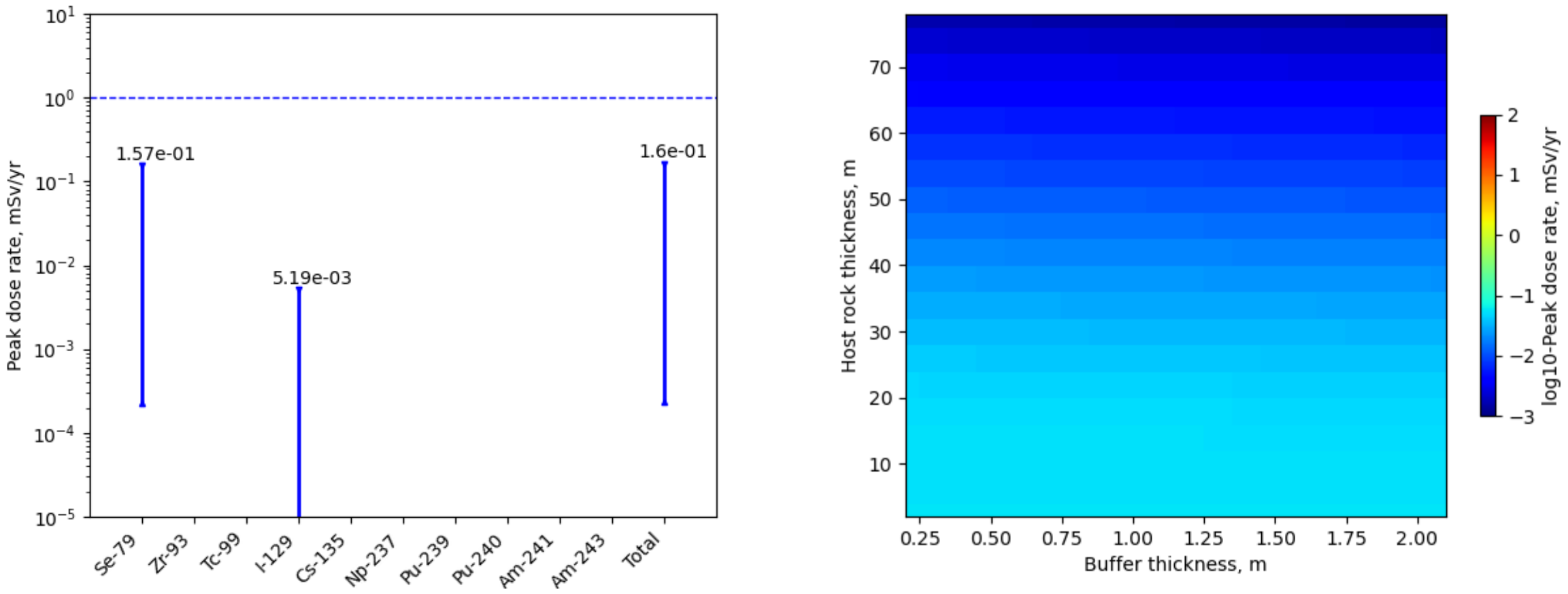

(a) (b)

Figure 5. Wet-repository results under parameter variation: (a) the 5th–95th percentile range of peak dose rates from 1,000 Monte Carlo realizations, which sample the waste-form leach rate, $K_d$ values and groundwater pore velocity, and (b) peak dose rate ($\log_{10}$ mSv/yr) as a function of bentonite buffer thickness and host rock thickness. In (a), the horizontal line marks the 1 mSv/yr screening benchmark. In (b), $K_d$ values are fixed at their reference values (Table 3) and the waste-form release rate is the maximum rate.

Table 1. Radionuclide inventory of the vitrified waste considered in this study, listed in descending order of activity at 1,000 years after reactor discharge. Activities are given in Bq per canister at 50 and 1,000 years after reactor discharge. For the ingrowth nuclides Pu-239 and Np-237, the maximum activity attained over the simulated period is also reported. Radionuclides in parentheses are short-lived progeny in secular equilibrium with their parents.

| Nuclide | Half-life, yr | Activity at 50 yr, Bq/can | Activity at 1,000 yr, Bq/can | Max. Activity, Bq/can |
| --- | --- | --- | --- | --- |
| Am-241 | 4.30E+02 | 3.50E+13 | 7.07E+12 | 3.50E+13 |
| Am-243 (Np-239) | 7.40E+03 | 8.10E+11 | 7.37E+11 | 8.10E+11 |
| Tc-99 | 2.10E+05 | 5.20E+11 | 5.18E+11 | 5.20E+11 |
| Pu-240 | 6.60E+03 | 3.30E+11 | 3.32E+11 | 3.32E+11 |
| Pu-239<br>(U-235m) | 2.40E+04 | 6.80E+10 | 8.82E+10 | 1.89E+11 |
| Zr-93<br>(Nb-93m) | 1.50E+06 | 7.20E+10 | 7.20E+10 | 7.20E+10 |
| Np-237<br>(Pa-233) | 2.10E+06 | 1.40E+10 | 1.96E+10 | 2.11E+10 |
| Cs-135 | 2.30E+06 | 1.80E+10 | 1.80E+10 | 1.80E+10 |
| Se-79 | 3.00E+05 | 3.20E+09 | 3.20E+09 | 3.20E+09 |
| I-129 | 1.60E+07 | 3.80E+07 | 3.80E+07 | 3.80E+07 |

Table 2. Ranges of $K_d$ values and retardation factors in each layer, along with the particle density and porosity. The bentonite $K_d$ values are from the L-SCIE database, assuming a pH of 6–8 and oxidizing species (Zavarin et al., 2022). The vadose-zone $K_d$ values are from Krupka et al. (2004). Where bentonite data are not available, montmorillonite data (for Pu) or clay data (for Tc-99) are used. In the MC simulations, log-uniform distributions between the minimum and maximum values are assumed for the bentonite $K_d$, while uniform distributions are assumed for the vadose zone and the aquifer. The biosphere dose conversion factor (BDCF) values are from Bechtel (2005), which does not report a value for Zr-93 or its decay product. Because Zr-93 has low mobility and its simulated concentrations are zero, this missing value does not affect our results.

| **Nuclide** | Bentonite ($\rho_C = 2750 \text{ kg}/m^3, \varepsilon_C = 0.36$) | | | | Vadose zone ($\rho_V = 2650 \text{ kg}/m^3, \varepsilon_V = 0.3$) | | | | **BDCF, mSv/yr per $Bq/m^3$** |
| --- | --- | --- | --- | --- | --- | --- | --- | --- | --- |
| | **Min. $K_d$, mL/g** | **Max. $K_d$, mL/g** | **Ref. $K_d$, mL/g** | **Ref. R** | **Min. $K_d$, mL/g** | **Max. $K_d$, mL/g** | **Ref. $K_d$, mL/g** | **Ref. R** | |
| Se-79 | 1.19E+01 | 5.64E+01 | 2.59E+01 | 4.57E+02 | 3.00E+00 | 1.50E+01 | 7.00E+00 | 1.31E+02 | 1.67E-05 |
| Zr-93 | 6.31E+02 | 1.58E+03 | 9.98E+02 | 1.76E+04 | 4.00E+01 | 2.50E+03 | 1.00E+03 | 1.86E+04 | NA |
| Tc-99 | 1.80E+00 | 2.77E+01 | 7.06E+00 | 1.25E+02 | 0.00E+00 | 6.00E-01 | 0.00E+00 | 1.00E+00 | 6.10E-07 |
| I-129 | 0.00E+00 | 0.00E+00 | 0.00E+00 | 1.00E+00 | 0.00E+00 | 1.50E+01 | 2.50E-01 | 5.64E+00 | 9.07E-05 |
| Cs-135 | 3.78E+01 | 6.67E+02 | 1.59E+02 | 2.80E+03 | 5.00E+02 | 4.00E+04 | 2.00E+03 | 3.71E+04 | 1.50E-05 |
| Np-237 | 4.22E+01 | 5.18E+03 | 4.68E+02 | 8.23E+03 | 2.00E+00 | 3.00E+01 | 1.50E+01 | 2.79E+02 | 1.88E-03 |
| Pu-239 | 1.64E+04 | 2.42E+04 | 1.99E+04 | 3.51E+05 | 5.00E+01 | 2.00E+03 | 6.00E+02 | 1.11E+04 | 2.50E-03 |
| Pu-240 | 1.64E+04 | 2.42E+04 | 1.99E+04 | 3.51E+05 | 5.00E+01 | 2.00E+03 | 6.00E+02 | 1.11E+04 | 2.43E-03 |
| Am-241 | 9.70E+03 | 1.70E+05 | 4.06E+04 | 7.15E+05 | 6.00E+01 | 1.30E+03 | 3.00E+02 | 5.57E+03 | 1.84E-03 |
| Am-243 | 9.70E+03 | 1.70E+05 | 4.06E+04 | 7.15E+05 | 6.00E+01 | 1.30E+03 | 3.00E+02 | 5.57E+03 | 2.58E-03 |

Table 3. Ranges of $K_d$ and retardation factors in each layer for the wet repository case along with the particle density (Nagra, 2002). In the MC simulations, log-uniform distributions between the minimum and maximum values are assumed.

| **Nuclide** | **Bentonite ($\rho_B = 2750\ \text{kg}/m^3$)** | | | | **Host rock ($\rho_R = 2716\ \text{kg}/m^3$)** | | | |
|---|---|---|---|---|---|---|---|---|
| | **Min. $K_d$, mL/g** | **Max. $K_d$, mL/g** | **Ref. $K_d$, mL/g** | **Ref. R** | **Min. $K_d$, mL/g** | **Max. $K_d$, mL/g** | **Ref. $K_d$, mL/g** | **Ref. R** |
| Se-79 | 0.00E+00 | 0.00E+00 | 0.00E+00 | 1.00E+00 | 0.00E+00 | 0.00E+00 | 0.00E+00 | 1.00E+00 |
| Zr-93 | 1.00E+03 | 4.00E+06 | 8.00E+04 | 3.91E+05 | 3.00E+02 | 3.00E+05 | 1.00E+04 | 1.99E+05 |
| Tc-99 | 5.00E+02 | 6.00E+05 | 6.00E+04 | 2.93E+05 | 5.00E+02 | 5.00E+05 | 5.00E+04 | 9.96E+05 |
| I-129 | 5.00E-02 | 5.00E+00 | 5.00E-01 | 2.71E+01 | 3.00E-03 | 4.00E-01 | 3.00E-02 | 2.28E+00 |
| Cs-135 | 3.00E+01 | 3.00E+02 | 1.00E+02 | 4.90E+02 | 9.00E+01 | 3.00E+03 | 5.00E+02 | 9.96E+03 |
| Np-237 | 6.00E+03 | 6.00E+05 | 6.00E+04 | 2.93E+05 | 5.00E+03 | 5.00E+05 | 5.00E+04 | 9.96E+05 |
| Pu-239 | 1.00E+03 | 3.00E+05 | 2.00E+04 | 9.78E+04 | 1.00E+03 | 3.00E+05 | 2.00E+04 | 3.98E+05 |
| Pu-240 | 1.00E+03 | 3.00E+05 | 2.00E+04 | 9.78E+04 | 1.00E+03 | 3.00E+05 | 2.00E+04 | 3.98E+05 |
| Am-241 | 1.00E+03 | 3.00E+05 | 2.00E+04 | 9.78E+04 | 1.00E+03 | 2.00E+05 | 2.00E+04 | 3.98E+05 |
| Am-243 | 1.00E+03 | 3.00E+05 | 2.00E+04 | 9.78E+04 | 1.00E+03 | 2.00E+05 | 2.00E+04 | 3.98E+05 |

Table 4. Approximate travel times of non-sorbing radionuclides from the repository to the aquifer or ground surface, as reported in safety assessments for several deep geological repositories (DGRs) and near-surface disposal facilities. The table also lists the repository depth (repo.) and the vertical distance (dist.) from the repository to the aquifer or ground surface. The travel times are approximate because they were read from figures or approximate values in the cited reports, most of which do not give exact numerical values.

| | Repo. depth, m | Dist. Aquifer, m | Travel time, yr | Reference |
| --- | --- | --- | --- | --- |
| Swedish DGR | 500 | 500 | 6 – 601 | Lindgren and Marsic (2025) |
| Yucca Mountain DGR | 300 | 300 | 3 – 1,000 | US DOE (2008); Ye et al. (2007) |
| Swiss DGR | 800 | 150 | 50,000 – 1,000,000 | Kosakowski (2004); Nagra (2024) |
| Hanford | Shallow | 100 | 1,000 – 1,600 | McMahon and Mayhew (2021) |
| Andrews | Shallow | 69 | >10,000 | WCS (2007); TCEQ (2008) |
| Nevada Test Site | Shallow | 220 | >30,000 | US DOE (2006) |

# Supplementary Information

Table S1. Dose rates calculated based on the reference BDCF in the Swiss DGR assessment (Walke et al., 2024). The release rate is based on the maximum matrix dissolution rate, while the release rate per repository assumes 5,875 canisters, which is equivalent to 4,700 MTHM.

Walke, R., Newson, R., Bruffell, L., Bykov, V. & Hunkeler, P. (2024): Post-Closure Biosphere Assessment. Nagra Arbeitsbericht NAB 24-06.

| | Inventory | Release rate | Release rate | BDCF | Dose rate | Dose rate |
| --- | --- | --- | --- | --- | --- | --- |
| | Bq/canister | Bq/yr/can | Bq/yr/repository | Sv/yr per Bq/yr | Sv/yr | mSv/yr |
| Se-79 | 3.20E+09 | 1.67E+04 | 9.79E+07 | 2.20E-14 | 2.15E-06 | 2.15E-03 |
| Tc-99 | 5.20E+11 | 2.71E+06 | 1.59E+10 | 2.20E-15 | 3.50E-05 | 3.50E-02 |
| I-129 | 3.80E+07 | 1.98E+02 | 1.16E+06 | 6.30E-13 | 7.33E-07 | 7.33E-04 |
| Np-237 | 2.11E+10 | 1.10E+05 | 6.46E+08 | 8.60E-14 | 5.55E-05 | 5.55E-02 |
| Total | | | | | | 9.34E-02 |